\documentclass[12pt,letterpaper]{article}

\usepackage[letterpaper,margin=1.3in,includefoot]{geometry}
\usepackage{amsmath,amssymb,amsthm,mathtools}
\usepackage{enumitem}

\usepackage{lmodern}

\usepackage{natbib}

\usepackage[hidelinks]{hyperref}

\hypersetup{pdftitle={Lim-Average Equilibrium in Stochastic Games},pdfauthor={Abraham Neyman}}

\newtheorem{theorem}{Theorem}[section]
\newtheorem{proposition}[theorem]{Proposition}
\newtheorem{lemma}[theorem]{Lemma}
\newtheorem{corollary}[theorem]{Corollary}
\theoremstyle{definition}
\newtheorem{definition}[theorem]{Definition}
\newtheorem{remark}[theorem]{Remark}

\newcommand{\E}{\mathbb{E}}

\title{Lim-Average Equilibrium in Stochastic Games}
\author{Abraham Neyman\thanks{The Hebrew University of Jerusalem.}}
\date{December 9, 2026}

\renewenvironment{abstract}
  {\begin{center}\bfseries\abstractname\end{center}\noindent}
  {\par}

\begin{document}

{\linespread{1}\selectfont\maketitle}

\begin{abstract}
We introduce a notion of long-run average equilibrium for stochastic
games, called a \emph{lim-average $\varepsilon$-equilibrium}. We prove
existence for every $\varepsilon>0$ in stochastic games with finitely
many players and states, bounded convex semialgebraic action sets in
finite-dimensional Euclidean spaces, and stage payoffs and transition probabilities
that are affine in each player's action. In particular, the result applies to
finite stochastic games with observable mixed actions.

Every lim-average $\varepsilon$-equilibrium is an $\varepsilon$-equilibrium
under each of four familiar payoff criteria. One may take the expectation
of the limit inferior or the limit superior of the realized average
payoffs, or take the limit inferior or the limit superior of the expected
average payoffs. For every player and every unilateral deviation, the
limit superior, as $n\to\infty$, of the gain in expected $n$-stage
average payoff is at most $\varepsilon$. Equivalently, the same profile
is an $\varepsilon$-equilibrium for every patient valuation of the
stream of expected stage payoffs.

\medskip
\noindent\textit{Keywords:} Stochastic games, lim-average equilibrium, patient valuations, observable mixed actions.\par
\noindent\textit{JEL classification:} C73, C72.
\end{abstract}

\section{Introduction}\label{sec:introduction}

Stochastic games, introduced by \citet{Shapley1953}, model dynamic strategic interaction in which the players' actions affect both their current payoffs and the evolution of the state.
A central question, which motivates this paper, concerns the existence of long-run average $\varepsilon$-equilibria for every $\varepsilon>0$.

The formulation of this question depends on how probability distributions over infinite payoff streams are compared.
Given an initial state, a strategy profile induces a probability distribution on plays
and hence a distribution over payoff streams for each player.\footnote{Even
under a pure strategy profile, random state transitions can give rise to
different payoff streams.}
A unilateral deviation by a player may change the distribution of her payoff stream.
A strategy profile is an $\varepsilon$-equilibrium if, according to the specified quantitative comparison, no player can gain more than $\varepsilon$ from a unilateral deviation.
Different comparisons lead to different notions of long-run average $\varepsilon$-equilibrium and hence to different existence questions.

In the von Neumann--Morgenstern approach, preferences over distributions
of outcomes are represented by the expected value of a utility function
on the outcomes themselves. Here the outcome for a player is her entire
payoff stream. \citet{Neyman2023} gave axiomatic characterizations of
two classes of preferences over deterministic payoff streams and named
the corresponding valuations \emph{patient} and \emph{impatient}.
An impatient valuation
averages the stage payoffs with nonincreasing weights. A patient
valuation agrees with the long-run average payoff whenever that
average exists.

If a player uses her valuation $u$ as her utility
function, she would evaluate a random stream $g=(g_t)_{t\ge1}$ by
$\E[u(g)]$. For an impatient valuation, this expectation is well
defined and equals $u(\E g)$, where $\E g=(\E g_t)_{t\ge1}$.
For a patient valuation, $u(\E g)$ is still well defined, but
$g\mapsto u(g)$ need not be measurable with respect to the
$\sigma$-algebra generated by the payoff coordinates. Hence
$\E[u(g)]$ may be undefined \citep[Section~2.11.9]{Neyman2023}.
How, then, can we compare the distributions induced by a prescribed
strategy profile and by a unilateral deviation?

We couple the two distributions by drawing the prescribed and deviating
payoff streams jointly, each with the distribution induced by its
strategy profile. We seek a coupling whose probability space admits a
measurable partition into two parts. On $\Omega_{=}$ the two streams agree at
every stage, so every patient valuation assigns them the same value.
On the complementary event $\Omega_{\le}$, we give each realized
deviating stream the most favorable value any patient valuation assigns
to it, and each realized prescribed stream the least favorable value.
If $\Omega_{\le}$ has positive probability, we require that even with
these choices the conditional expected gain from deviating on
$\Omega_{\le}$ be at most $\varepsilon$.

Both extreme values are measurable functions of the realized stream.
For a bounded stream $g$, write
\[
 \overline g_n=\frac1n\sum_{t=1}^n g_t,\qquad
 \underline g=\liminf_{n\to\infty}\overline g_n,\qquad
 \overline g=\limsup_{n\to\infty}\overline g_n .
\]
A patient valuation is a linear functional on $\ell_\infty$ satisfying
$\underline g\le u(g)\le\overline g$ for every bounded stream $g$.
For each $g$ both bounds are attained by patient valuations
\citep[Theorem~2 and Lemma~2]{Neyman2023}. Thus, writing $\mathcal U$
for the set of patient valuations, we use
$\overline{g^*}=\max_{u\in\mathcal U}u(g^*)$ for the deviating stream
$g^*$ and $\underline g=\min_{u\in\mathcal U}u(g)$ for the prescribed
stream $g$. Their measurability follows from that of the finite averages.

\begin{definition}[Lim-average $\varepsilon$-equilibrium]
\label{def:lim-average-e-equilibrium}
Fix an initial state $s$ and a strategy profile $\sigma$. For each
player~$i$ and each unilateral deviation $\tau^i$, let $g$ and $g^*$
denote her payoff streams under $\sigma$ and $(\sigma^{-i},\tau^i)$,
respectively. The profile $\sigma$ is a \emph{lim-average
$\varepsilon$-equilibrium from $s$} if, for every such $i$ and $\tau^i$,
there exist a coupling of $g$ and $g^*$ and a measurable partition
$\Omega=\Omega_{=}\sqcup\Omega_{\le}$ such that
\begin{equation}\label{eq:coupling-partition}
 \begin{aligned}
 g^*&=g \quad\text{on }\Omega_{=},\\
 \E[\overline{g^*}\mid\Omega_{\le}]
   &\le \E[\underline g\mid\Omega_{\le}]+\varepsilon
   \quad\text{if }\mathbb P(\Omega_{\le})>0 .
 \end{aligned}
\end{equation}
A profile is a lim-average $\varepsilon$-equilibrium if it is one
from every initial state.
\end{definition}

This definition applies to any game in which strategy profiles induce
distributions over bounded payoff streams. Equivalently, one can remove
a common component of the same weight from the two distributions and
compare the residual distributions (Section~\ref{subsec:lim-average-properties}).

Applying the upper bound to the deviating stream and the lower bound
to the prescribed stream on the entire coupling space would require
\begin{equation}\label{eq:Erobustpatientequilibrium}
 \E^s_{(\sigma^{-i},\tau^i)}\overline{r^i}
 \le \E^s_\sigma\underline{r^i}+\varepsilon
 \qquad(\forall i,\tau^i),
\end{equation}
where $s$ is the initial state and $r^i=(r_t^i)_{t\ge1}$ is player~$i$'s
payoff stream.
When player~$i$ does not deviate ($\tau^i=\sigma^i$), the two
payoff-stream laws coincide and her gain is zero. Even in this case,
\eqref{eq:Erobustpatientequilibrium} requires
$\E^s_\sigma[\overline{r^i}-\underline{r^i}]\le\varepsilon$.
Thus the full range of values that patient valuations assign to
player~$i$'s realized payoff stream would have expected width at most
$\varepsilon$ under $\sigma$. Such precision is desirable for evaluating the
prescribed profile itself. Remark~\ref{rem:uniform-equilibrium} gives
a prescribed profile for which this expected width exceeds $9/56$ for
player~1. When she follows her prescribed strategy, we can couple the
two streams identically and take $\Omega_{=}=\Omega$.

Since the streams agree on $\Omega_{=}$ and the lower average of each
stream is at most its upper average, \eqref{eq:coupling-partition}
bounds the gain from deviating by $\varepsilon$ when both streams
are evaluated by their expected upper averages or both by their
expected lower averages. Proposition~\ref{prop:implications} also
shows that the upper average of the gain in expected stage payoffs
is at most $\varepsilon$. Hence the same bound holds for every patient
valuation of the stream of expected payoffs.

Theorem~\ref{thm:main} establishes the existence of a lim-average
$\varepsilon$-equilibrium for every $\varepsilon>0$ in stochastic games with finitely many
players and states, bounded convex semialgebraic action sets in
finite-dimensional Euclidean spaces, and stage payoffs and transition probabilities
that are affine in each player's action. In particular, every finite stochastic
game in which the players observe the mixed actions chosen at each
stage admits a lim-average $\varepsilon$-equilibrium from all initial
states for every $\varepsilon>0$.
For each fixed patient valuation, we also
obtain an equilibrium payoff by taking a convergent subsequence of
the payoffs of the approximating profiles
(Section~\ref{sec:consequences}).

The construction also identifies when the two plays can first differ.
Let $T$ be the first stage at which the deviating player departs from
her prescribed action. If $T=\infty$, the plays coincide. At almost
every finite history of first departure, her expected upper average
under the deviation is at most her prescribed expected lower average
plus $\varepsilon$. The prescribed lower average can be replaced by
the $k$-stage average for any $k>m_\varepsilon T$. In this comparison
the deviator's upper average can also be replaced by the $n$-stage
average for any $n>m_\varepsilon T$. One $m_\varepsilon$ works for all
initial states, players, and deviations.

One economic interpretation of observable mixed actions is a game with
finitely many types, each represented by an atomless population with a
common payoff. The fraction of each type choosing each pure action is
publicly observed. Any distribution over that type's finite action set
can be implemented by partitioning its members into groups of the
specified masses. If stage payoffs and transitions are affine in each
type's distribution, Theorem~\ref{thm:main} applies with types as
players. A unilateral deviation is then a coordinated change of the
action assignment within one type.
Observable mixed actions also appear in the repeated-game folk theorem of
\citet{FudenbergMaskin1986}, while the stochastic-game folk theorem of
\citet{Dutta1995} assumes state independence of the long-run feasible
payoff set and of the minmax levels.

Observability suggests a simple way to sustain a plan. Once a player
departs from it, the others can punish her at her minmax level. The
difficulty is to find a plan whose continuation payoff at each possible
first departure covers what the player can obtain by changing her action
and then facing punishment in the resulting state. A payoff above the
initial minmax level alone gives no such assurance. Even a stationary
equilibrium for an arbitrarily small positive discount rate can fail. In the two-state example following Theorem~\ref{thm:main}, every such
equilibrium yields a long-run payoff of zero to a player who can secure
$1/2$ at every stage.

\subsection{Related literature}

A uniform equilibrium payoff requires the same approximating profile
to support the payoff at every sufficiently long horizon. For finite
two-player stochastic games, \citet{MertensNeyman1981,MertensNeyman1982}
established the uniform value in the zero-sum case, and
\citet{Vieille2000a,Vieille2000b} established existence of a uniform
equilibrium payoff in the nonzero-sum case. The approximating profiles
can also be chosen to satisfy \eqref{eq:Erobustpatientequilibrium}.\footnote{In
Vieille's reduction the averages converge along each play of the
recursive game. In a solvable set the players monitor the realized
averages, and after punishment begins the opponent can bound the
deviator's expected upper average. See \citet[proof of Proposition~49]{Vieille2000a}
and \citet{MertensNeyman1982}. \citet{Solan2000} includes both bounds
in his definition of equilibrium payoff and proves existence for
two-player games with at most two nonabsorbing states.}
With more than two players, general existence remains open even for
each of the four long-run average criteria separately when only
realized actions are observed \citep{SolanVieille2015}. In continuous
time, \citet{Neyman2017} proves existence of a uniform equilibrium
payoff for any finite number of players, with approximating profiles
also satisfying the continuous-time analogue of
\eqref{eq:Erobustpatientequilibrium}. In discrete time the
lim-average equilibrium constructed here can fail to be a uniform
$\varepsilon$-equilibrium (Remark~\ref{rem:uniform-equilibrium}).

\citet[Theorem~2.3]{SolanVieille2002} prove that every finite
stochastic game admits a uniform extensive-form correlated equilibrium
payoff with an autonomous correlation device.\footnote{For absorbing
games, \citet[Theorem~3.3]{SolanVohra2002} prove existence of a uniform
normal-form correlated equilibrium payoff with a single private
recommendation to each player before play begins.}
Their construction also yields the correlated analogue of
\eqref{eq:Erobustpatientequilibrium}. We use their auxiliary one-stage
games with discounted minmax continuation payoffs. In our setting,
observing mixed actions makes a departure from the prescribed action
detectable without a correlation device. Coupling the plays up to the
first departure gives the payoff comparisons conditional on the
history at which it occurs.

\section{Stochastic games and lim-average equilibrium}
\label{sec:stochastic-games}

\subsection{The stochastic game}

A stochastic game with finitely many states and players is specified by a tuple
\[
        \Gamma=(I,S,(A^i(s))_{i\in I,s\in S},r,q),
\]
where $I$ is a finite set of players, $S$ is a finite set of states,
and, for every player $i$ and state $s$, $A^i(s)$ is the set of actions
of player $i$ at state $s$.  The action sets need not be
finite.  Write
\[
        A(s)=\prod_{i\in I}A^i(s)
\]
for the set of action profiles at state $s$.

For every state $s$, the stage-payoff function is
\[
        r(s,\cdot):A(s)\longrightarrow \mathbb R^I,
\]
and $r^i(s,a)$ denotes the stage payoff of player $i$ when the current
state is $s$ and the action profile is $a$.  The transition function is
\[
        q(s,\cdot):A(s)\longrightarrow \Delta(S),
\]
where $q(s,a)[s']$ is the probability that the next state is $s'$ when
the current state is $s$ and the action profile is $a$.

When the action sets are infinite, the usual measurability assumptions
are imposed so that strategies and the induced probability distribution
over plays are well defined.  The main existence result below
specializes to action sets contained in finite-dimensional Euclidean
spaces, where the relevant topological and algebraic assumptions will be
stated explicitly.

A play of the stochastic game is a sequence
\[
        (s_1,a_1,s_2,a_2,\ldots)
\]
such that $a_t\in A(s_t)$.  At stage $t$, the players observe the history
\[
        h_t=(s_1,a_1,\ldots,s_{t-1},a_{t-1},s_t),
\]
each player $i$ chooses an action $a^i_t$ in $A^i(s_t)$, and receives the stage payoff
\[
        r^i(s_t,a_t),
\]
where $a_t$ is the action profile $(a^i_t)_i$, and the next state is drawn according to
\[
        q(s_t,a_t).
\]

A behavioral strategy $\sigma^i$ of player $i$ assigns, after every
finite history $h_t$, a probability distribution over $A^i(s_t)$.
A strategy profile is denoted
\[
        \sigma=(\sigma^i)_{i\in I}.
\]
An initial state $s$ and a strategy profile $\sigma$ define a probability distribution
\[
        \mathbb P^s_\sigma
\]
over plays.

\subsection{Properties of lim-average \texorpdfstring{$\varepsilon$}{epsilon}-equilibria}
\label{subsec:lim-average-properties}

Fix an initial state $s$. In each of the following definitions, the
inequality is required to hold for every player~$i$ and every strategy
$\tau^i$ of player~$i$.

A strategy profile $\sigma$ is a \emph{limsup-average
$\varepsilon$-equilibrium from $s$} if
\begin{equation}\label{eq:limsup-equilibrium}
 \E^s_{(\sigma^{-i},\tau^i)}\overline{r^i}
 \le \E^s_\sigma\overline{r^i}+\varepsilon.
\end{equation}
Similarly, $\sigma$ is a \emph{liminf-average
$\varepsilon$-equilibrium from $s$} if
\begin{equation}\label{eq:liminf-equilibrium}
 \E^s_{(\sigma^{-i},\tau^i)}\underline{r^i}
 \le \E^s_\sigma\underline{r^i}+\varepsilon.
\end{equation}

In both definitions, the upper or lower limit of the average payoff
is taken along each play before taking the expectation. One may also
first take the expectation of the payoff stream and then apply a
patient valuation. Write $\E^s_\sigma r^i=(\E^s_\sigma r_t^i)_{t\ge1}$
for the stream of expected stage payoffs. We call $\sigma$ an \emph{$E$-lim-average
$\varepsilon$-equilibrium from $s$} if
\begin{equation}\label{eq:E-lim-average-equilibrium}
 \max_{u\in\mathcal U}
 u\bigl(\E^s_{(\sigma^{-i},\tau^i)}r^i
       -\E^s_\sigma r^i\bigr)
 \le \varepsilon.
\end{equation}
By linearity, this is equivalent to
\[
 u\bigl(\E^s_{(\sigma^{-i},\tau^i)}r^i\bigr)
 \le u\bigl(\E^s_\sigma r^i\bigr)+\varepsilon
 \qquad\text{for every }u\in\mathcal U.
\]

\begin{proposition}\label{prop:implications}
Every lim-average $\varepsilon$-equilibrium $\sigma$ from $s$ satisfies
\eqref{eq:limsup-equilibrium}, \eqref{eq:liminf-equilibrium}, and
\eqref{eq:E-lim-average-equilibrium}.
Moreover, for each player $i$ and each deviation $\tau^i$, if a
patient valuation $u$ is measurable under the laws of $r^i$ induced
from $s$ by $\sigma$ and by $(\sigma^{-i},\tau^i)$, then
\[
 \E^s_{(\sigma^{-i},\tau^i)}[u(r^i)]
 \le \E^s_\sigma[u(r^i)]+\varepsilon .
\]
\end{proposition}

\begin{proof}
Fix a player $i$ and a deviation $\tau^i$. On the coupling of
Definition~\ref{def:lim-average-e-equilibrium}, let $g$ be her payoff stream under $\sigma$ and $g^*$
her payoff stream under $(\sigma^{-i},\tau^i)$. Write $\E$ and
$\mathbb P$ for expectation and probability on this coupling.
On $\Omega_{=}$ the stream $g^*-g$ is zero. On $\Omega_{\le}$ its
upper average is at most $\overline{g^*}-\underline g$. Thus
\eqref{eq:coupling-partition} gives
\begin{equation}\label{eq:partition-gain}
 \E\,\overline{g^*-g}
 \le \E\!\left[\mathbf 1_{\Omega_{\le}}
                  (\overline{g^*}-\underline g)\right]
 \le \varepsilon\,\mathbb P(\Omega_{\le})\le\varepsilon .
\end{equation}
Both $\overline{g^*}-\overline g$ and $\underline{g^*}-\underline g$
are at most $\overline{g^*-g}$. Taking expectations gives
\eqref{eq:limsup-equilibrium} and \eqref{eq:liminf-equilibrium},
respectively.
For every patient valuation $u$, linearity and the upper-average bound
give $u(g^*)-u(g)=u(g^*-g)\le\overline{g^*-g}$. If $u$ is
measurable under both payoff-stream laws, taking expectations and
applying \eqref{eq:partition-gain} gives the expected-utility inequality.

For the stream of expected payoffs, boundedness and Fatou's lemma give
\[
 \overline{\,\E^s_{(\sigma^{-i},\tau^i)}r^i-\E^s_\sigma r^i\,}
 =\limsup_{n\to\infty}\E[\overline{g^*}_n-\overline g_n]
 \le \E\,\overline{g^*-g}\le\varepsilon .
\]
The upper average on the left is the maximum over patient valuations in
\eqref{eq:E-lim-average-equilibrium}.
\end{proof}

The same partition gives an interpretation of $\varepsilon$ in terms
of patient valuations. Put $\mathbf 1=(1,1,\ldots)$. On $\Omega_{=}$,
$g^*=g\le g+\varepsilon\mathbf 1$ coordinatewise. Since
$u(g+\varepsilon\mathbf 1)=u(g)+\varepsilon$ for every patient
valuation $u$, \eqref{eq:partition-gain} gives
\[
 \E\!\left[\mathbf 1_{\Omega_{\le}}\max_{u\in\mathcal U}u(g^*)\right]
 \le
 \E\!\left[\mathbf 1_{\Omega_{\le}}\min_{u\in\mathcal U}
                   u(g+\varepsilon\mathbf 1)\right].
\]
Thus the two distributions can be compared after adding the constant
$\varepsilon$ to the prescribed stream at every stage. The comparison
is well defined because the maximum and minimum are measurable.

\paragraph{An equivalent formulation in terms of the two laws.}
For fixed $s$, $i$, and $\tau^i$, the comparison in
Definition~\ref{def:lim-average-e-equilibrium} holds if and only if the
two payoff-stream laws admit the following decomposition. For some
$p\in[0,1]$, the same lottery over streams enters both laws with weight
$1-p$. With the remaining probability $p$ their respective
lotteries have laws $\mu^s_\sigma$ and
$\mu^s_{(\sigma^{-i},\tau^i)}$. If $p>0$, require
\[
 \int \overline g\,d\mu^s_{(\sigma^{-i},\tau^i)}(g)
 \le \int \underline g\,d\mu^s_\sigma(g)+\varepsilon .
\]
Indeed, the partition in \eqref{eq:coupling-partition} gives this decomposition by conditioning
on its two parts of positive probability. Conversely, on the common
component draw the same stream for both profiles, and on the residual
component draw from the two residual laws independently. Components
of probability zero may be omitted.

\subsection{The first departure as a stopping time}\label{subsec:marked-histories}

Theorem~\ref{thm:main} compares two plays at a common stopping time
$T$. In the deviating play, $T$ is the first stage at which the player
departs from her prescribed action. In the prescribed play she follows
that action at every stage. On that play the corresponding date is a
randomized stopping time.

In each play, as long as the rule has not stopped, a measurable
function of $(h_t,a_t)$ gives the probability of stopping at stage~$t$.
The decision is made after the actions and before the next state is
drawn, using randomization independent of that transition given
$(h_t,a_t)$. Put $T=\infty$ if the rule never stops. Play continues
after $T$. The auxiliary randomization is unobserved by the players,
and the marginal law of play is the law induced by the indicated profile.

Write $\mathcal H_t$ for the $\sigma$-algebra generated by the
pre-action history $h_t$ and the indicators $\mathbf 1_{\{T\le j\}}$,
$j\le t$. Then $T$ is a stopping time for this enlarged filtration.
On $\{T<\infty\}$, conditioning on $\mathcal H_T$ amounts to
conditioning on $(T,h_T)$. The stopped history therefore specifies
the state at $T$ and leaves the stage-$T$ actions free to differ
between the two plays.

To couple the plays, suppose that their laws agree on $\{T=\infty\}$
and give the same distribution of $(T,h_T)$ on $\{T<\infty\}$,
including the mass of that event. On the first event draw one common
play. On the second draw a common $(T,h_T)$ and then draw the two
continuations from their respective conditional laws, starting with
the stage-$T$ actions. These conditional laws exist on the standard
Borel spaces of Theorem~\ref{thm:main}. This gives the required
coupling, using each event with its common probability.

\begin{remark}[When a stopping time determines the partition]
Fix a filtration $(\mathcal F_t)_{t\ge1}$ on the coupling space.
A given partition is of the form $\Omega_{=}=\{T=\infty\}$ and
$\Omega_{\le}=\{T<\infty\}$ for a stopping time $T$ if and only if
$\Omega_{\le}=\bigcup_{t\ge1}B_t$ for increasing events
$B_t\in\mathcal F_t$. Indeed, given $T$, take $B_t=\{T\le t\}$.
Conversely, given the $B_t$, take $T=\inf\{t:\omega\in B_t\}$,
with $\inf\varnothing=\infty$. The same criterion holds up to null sets.
For example, if $\Omega_{=}$ is the entire event that the two payoff
streams coincide, the first stage at which they differ determines the
partition in the filtration generated by the two streams.
The payoff comparison on $\{T<\infty\}$ allows gains at some stopped
histories to offset losses at others. Theorem~\ref{thm:main} gives a
profile for which the comparison holds at almost every finite stopped history.
\end{remark}

\section{The main existence theorem}\label{sec:main-theorem}

Consider a stochastic game with finitely many players and states as in
Section~\ref{sec:stochastic-games}. We impose the following assumptions.
\begin{enumerate}[label=(A.\arabic*)]
\item\label{ass:actions} For every $i$ and $s$, $A^i(s)$ is a nonempty
bounded convex semialgebraic subset of a finite-dimensional Euclidean
space.
\item\label{ass:multilinear} For every $s$, $i$, and $s'$, the functions
$a\mapsto r^i(s,a)$ and $a\mapsto q(s,a)[s']$ are \emph{multi-affine}, meaning that
each is affine in each player's action when the other actions are held fixed.
\end{enumerate}
In coordinates on the affine hull of each action set, such a function
is a polynomial of degree at most one in each player's block of
coordinates. Equivalently, adjoining a constant coordinate $1$ to
each player's action gives a multilinear representation.

\begin{theorem}\label{thm:main}
Under \ref{ass:actions} and \ref{ass:multilinear}, for every
$\varepsilon>0$ the game has a lim-average $\varepsilon$-equilibrium
$\sigma$ from every initial state.

Moreover, $\sigma$ and an integer $m_\varepsilon\ge1$ can be chosen
so that, for every initial state $s$, player~$i$, and deviation
$\tau^i$, there exist a coupling and partition satisfying
Definition~\ref{def:lim-average-e-equilibrium} with the following
properties.
\begin{enumerate}[label=(\alph*)]
\item\label{part:stopped-history}
The two plays have a common stopping time $T$ for the enlarged
filtrations of Section~\ref{subsec:marked-histories}. In the deviating
play, $T$ is the first stage at which player~$i$ departs from her
prescribed action. The plays coincide on $\Omega_{=}=\{T=\infty\}$. On
$\Omega_{\le}=\{T<\infty\}$ they have the same stopped history
$(T,h_T)$, and at almost every such history
\begin{equation}\label{eq:stop-limit}
 \E^s_{(\sigma^{-i},\tau^i)}
       [\overline{r^i}\mid\mathcal H_T]
 \le \E^s_\sigma[\underline{r^i}\mid\mathcal H_T]+\varepsilon.
\end{equation}
\item\label{part:finite-stopped-history}
For the same coupling, at almost every finite stopped history,
\begin{equation}\label{eq:stop-finite}
 \E^s_{(\sigma^{-i},\tau^i)}
       [\overline{r^i}\mid\mathcal H_T]
 \le \E^s_\sigma[\overline{r^i}_k\mid\mathcal H_T]+\varepsilon
 \qquad(k>m_\varepsilon T).
\end{equation}
\item\label{part:both-finite-stopped-history}
At almost every such history, for all $n,k>m_\varepsilon T$,
\begin{equation}\label{eq:stop-both-finite}
 \E^s_{(\sigma^{-i},\tau^i)}
       [\overline{r^i}_n\mid\mathcal H_T]
 \le \E^s_\sigma[\overline{r^i}_k\mid\mathcal H_T]+\varepsilon.
\end{equation}
\end{enumerate}
\end{theorem}

In part~\ref{part:stopped-history}, the comparison holds at the
history of the first departure. Averaging over finite stops when their
event has positive probability gives the inequality in Definition~\ref{def:lim-average-e-equilibrium}.
Part~\ref{part:finite-stopped-history} also permits the prescribed
stream to be evaluated at any horizon sufficiently long relative to
the stopping date, with the average taken from stage~$1$.
In part~\ref{part:both-finite-stopped-history}, the horizons for the
deviating and prescribed plays can be chosen separately. The threshold depends on
the date of first departure, as illustrated by
Remark~\ref{rem:uniform-equilibrium}.

The restriction on the horizon also relates to patient valuations. In the topology of
\citet[Section~3.2]{Neyman2023}, every neighborhood of a patient
valuation contains all sufficiently long $n$-stage average
valuations.\footnote{Fix a stopping date $t$ and put $e_1=(1,0,0,\ldots)$.
Since $v\mapsto v(e_1)$ is continuous in this topology and every
patient valuation vanishes on $e_1$, the set of valuations satisfying
$v(e_1)<1/(m_\varepsilon t)$ is a neighborhood of every patient
valuation. Among the $n$-stage valuations it contains precisely those
with $n>m_\varepsilon t$, since $u_n(e_1)=1/n$.}

The theorem concerns the incentives to deviate. The payoffs of the
prescribed profiles may depend on the choice of a patient valuation.
Section~\ref{sec:consequences} considers equilibrium payoffs when
one such valuation is fixed.

\paragraph{Why a fixed discount rate can fail.}
Consider a two-player zero-sum game with observable mixed actions and
two states. Play starts in the nonabsorbing state, whose entries give
player~1's stage payoff. The starred entry leads to an absorbing state
with payoff zero thereafter. All other entries return to the initial
state.
\[
 \begin{array}{c|cc}
   & L & R \\ \hline
 T & 1/2 & 1 \\
 B & 1 & 0^{*}
 \end{array}
\]
Fix any discount rate $0<\lambda\le1$ and let $v_\lambda$ be the
discounted value at the initial state. The payoff matrix with
continuation value $v_\lambda$ is
$\left(\begin{smallmatrix}a&b\\b&0\end{smallmatrix}\right)$,
where $a=(1-\lambda)v_\lambda+\lambda/2$ and $b=a+\lambda/2$.
Since $b>a>0$, its unique saddle point is completely mixed.
Thus the equilibrium assigns positive probabilities to $B$ and $R$.
Their product is the probability of absorption at each visit to the
initial state. Under any stationary discounted equilibrium this
probability is constant, so absorption occurs almost surely. Player~1's long-run average payoff is therefore zero.
By always playing $T$ she keeps the game in the initial state and
receives at least $1/2$ at every stage, whatever punishment follows.
Thus even supplementing the stationary plan with a punishment at the
first observed deviation cannot sustain it for $\varepsilon<1/2$.

\section{Proof of the main theorem}
\label{sec:proof}

Let
\[
 R:=\sup_{i\in I,\,s\in S,\,a\in A(s)}|r^i(s,a)|<\infty.
\]
The finiteness of $R$ follows from the finiteness of the player and
state sets and the fact that the multi-affine stage payoffs extend
continuously to the compact product of the closures of the action sets.

\subsection{Discounted individual-rationality payoff levels}
\label{subsec:discounted-individual-rationality}

Fix a player $i\in I$. For $\lambda\in(0,1]$, a strategy profile
$\rho$, and an initial state $s$, the normalized
$\lambda$-discounted payoff of player $i$ is
\[
 \gamma^i_\lambda(\rho)(s)
 :=
 \E^s_\rho\left[
  \lambda\sum_{t=1}^{\infty}(1-\lambda)^{t-1}r^i_t
 \right].
\]
The $\lambda$-discounted individual-rationality payoff level of
player $i$ is
\begin{equation}
\label{eq:minmax-value}
 \underline v^i_\lambda(s)
 :=
 \mathop{\inf\vphantom{\sup}}\limits_{\sigma^{-i}}
 \mathop{\sup\vphantom{\inf}}\limits_{\tau^i}
 \gamma^i_\lambda(\sigma^{-i},\tau^i)(s),
\end{equation}
where $\sigma^{-i}$ ranges over profiles of behavioral strategies,
one for each player $j\neq i$, and $\tau^i$ ranges over pure
strategies of player $i$.

The function $\underline v^i_\lambda$ is the unique solution of the
dynamic programming equation
\begin{equation}
\label{eq:shapley-minmax}
 \underline v^i_\lambda(s)
 =
 \mathop{\inf\vphantom{\sup}}\limits_{b^{-i}\in A^{-i}(s)}
 \mathop{\sup\vphantom{\inf}}\limits_{a^i\in A^i(s)}
 \left\{
  \lambda r^i(s,b^{-i},a^i)
  +(1-\lambda)\sum_{s'\in S}q(s,b^{-i},a^i)[s']\,
        \underline v^i_\lambda(s')
 \right\},
\end{equation}
where $A^{-i}(s)=\prod_{j\neq i}A^j(s)$.

The supremum in \eqref{eq:shapley-minmax} can be taken over pure
actions of player $i$, since the expression being maximized is
affine in her mixing probabilities. For the infimum, convexity of the action
sets and separate affinity of the payoff and transition functions imply
that replacing each mixed action $\hat b^j$ of a player $j\neq i$ by
its barycenter $b^j\in A^j(s)$ leaves the expression unchanged for
every action $a^i$ of player $i$. Thus the infimum can also be taken
over pure action profiles of the other players. The existence and
uniqueness of the solution to \eqref{eq:shapley-minmax} follow from
the usual contraction argument for discounted stochastic games. See
also \cite{Neyman2003Minmax}.

\begin{lemma}
\label{lem:semialgebraic-minmax}
For every player $i$ and state $s$, the function
\[
 (0,1]\ni\lambda\longmapsto\underline v^i_\lambda(s)
\]
is bounded and semialgebraic. Therefore, the limit
\begin{equation}
\label{eq:limit-minmax}
 \underline v^i(s):=\lim_{\lambda\downarrow0}
                    \underline v^i_\lambda(s)
\end{equation}
exists.
\end{lemma}

\begin{proof}
Fix a player $i$. For every $\lambda\in(0,1]$, the vector
$(\underline v^i_\lambda(s))_{s\in S}\in\mathbb R^S$
is the unique solution of \eqref{eq:shapley-minmax}.
As the action sets and the payoff and transition functions
are semialgebraic, the projection theorem for semialgebraic
sets implies that
\[
 \left\{
 \left(\lambda,(\underline v^i_\lambda(s))_{s\in S}\right):
 0<\lambda\le1
 \right\}
\]
is semialgebraic. Therefore, for every $s\in S$, its
projection onto the coordinates
$(\lambda,\underline v^i_\lambda(s))$ is semialgebraic.

Since $|\underline v^i_\lambda(s)|\le R$, the function
$\lambda\mapsto\underline v^i_\lambda(s)$ is bounded
and semialgebraic, and therefore its limit as
$\lambda\downarrow0$ exists.
\end{proof}

\subsection{Auxiliary strategic games}

Let
\[
        \boldsymbol\lambda=(\lambda^i)_{i\in I}\in(0,1]^I.
\]
Following \citet[Section~4.1]{SolanVieille2002}, for each state $s$
consider the one-stage strategic game $G_{\boldsymbol\lambda}(s)$
with action sets $A^i(s)$ and payoff to
player $i$
\begin{equation}
\label{eq:aux-payoff}
 U^i_{\boldsymbol\lambda}(s,a)
 :=
 \lambda^i r^i(s,a)
 +(1-\lambda^i)
 \sum_{s'\in S}
 q(s,a)[s']\,
 \underline v^i_{\lambda^i}(s').
\end{equation}
The use of a one-stage game with discounted continuation payoffs goes
back to \citet{Shapley1953} for zero-sum games and \citet{Fink1964}
for $n$-player games. Here, as in \citet{SolanVieille2002}, each
player's continuation payoff is her discounted minmax payoff.
\citet[eq.~(11)]{SolanVieille2002} evaluate both streams by the expected
upper average. In their final profile the block structure gives almost
sure convergence of the prescribed averages. Combining their bound on
the minmax payoff at the first departure with the upper-average
punishments of \citet{Neyman2003Minmax} then gives the correlated
analogue of \eqref{eq:Erobustpatientequilibrium}
\citep[proof of Theorem~3.4 and Section~4.2]{SolanVieille2002}.

For $\eta>0$, call $a\in A(s)$ an
$\eta\boldsymbol\lambda$-equilibrium if
\begin{equation}
\label{eq:etalambda}
 U^i_{\boldsymbol\lambda}(s,a^{-i},b^i)
 -
 U^i_{\boldsymbol\lambda}(s,a)
 \leq
 \eta\lambda^i
\end{equation}
for every player $i$ and every $b^i\in A^i(s)$.

\begin{lemma}
\label{lem:aux-equilibrium}
For every $\eta>0$, state $s$, and
$\boldsymbol\lambda\in(0,1]^I$, the game
$G_{\boldsymbol\lambda}(s)$ has a pure
$\eta\boldsymbol\lambda$-equilibrium.
\end{lemma}

\begin{proof}
For every player $i$ and state $s$, let $\overline A^i(s)$
denote the closure of $A^i(s)$. As $A^i(s)$ is bounded
and convex, $\overline A^i(s)$ is compact and convex.
By the polynomial representation of a multi-affine function,
each payoff function $U^i_{\boldsymbol\lambda}(s,\cdot)$
has a unique continuous extension
$\overline U^i_{\boldsymbol\lambda}(s,\cdot)$ to
$\prod_{j\in I}\overline A^j(s)$.
The extension is again multi-affine.

Therefore, the corresponding strategic game
$\overline G_{\boldsymbol\lambda}(s)$ has a pure Nash
equilibrium $\overline a$, since its action sets are
compact and convex, and its payoff functions are
continuous and affine in each player's own action.

By continuity, any $a\in A(s)$ sufficiently close to
$\overline a$ is an $\eta\boldsymbol\lambda$-equilibrium
of $G_{\boldsymbol\lambda}(s)$. Such an $a$ exists since
$A(s)$ is dense in $\prod_{j\in I}\overline A^j(s)$.
\end{proof}

If $a$ is an $\eta\boldsymbol\lambda$-equilibrium, then
\eqref{eq:shapley-minmax} and \eqref{eq:etalambda} imply
\begin{equation}
\label{eq:aux-above-minmax}
 U^i_{\boldsymbol\lambda}(s,a)
 \geq
 \underline v^i_{\lambda^i}(s)
 -
 \eta\lambda^i.
\end{equation}

\subsection{Two Mertens--Neyman lemmas}
\label{subsec:MN-lemmas}

The next two lemmas isolate ingredients of the proof of
\citet{MertensNeyman1981}. See also the stochastic-process
formulation in \cite[Lemma~1]{Neyman2003Minmax} and the discussion
following it. We state and prove these ingredients in the form needed
here. In particular, Lemma~\ref{lem:MN-process} makes explicit the
conditional conclusions at stopping times and their dual upper-bound
counterparts.

\begin{lemma}[Choice of counter]\label{lem:counter}
There exists a strictly decreasing integrable function
\[
        \Lambda:(1,\infty)\longrightarrow(0,1]
\]
with the following property. For every bounded semialgebraic function
$\lambda\mapsto v_\lambda$ on $(0,1]$, every $A>0$, and every
$\eta>0$, there exists $M>1$ such that
\begin{equation}\label{eq:small-Lambda}
        \Lambda(M)<\eta,
\end{equation}
\begin{equation}\label{eq:counter-integrability}
        \int_M^\infty\Lambda(c)\,dc\le\eta,
\end{equation}
\begin{equation}\label{eq:slow-value}
 |v_{\Lambda(c')}-v_{\Lambda(c)}|
 \le\eta\Lambda(c)
 \qquad
 (c,c'\ge M,\ |c'-c|\le A),
\end{equation}
and
\begin{equation}\label{eq:small-lambda}
        |v_{\Lambda(c)}-v_0|\le\eta
        \qquad(c\ge M),
\end{equation}
where $v_0:=\lim_{\lambda\downarrow0}v_\lambda$.
\end{lemma}

\begin{proof}
Define
\[
 \Lambda(c)=
 \begin{cases}
  \displaystyle\frac1c, & 1<c\le e,\\[6pt]
  \displaystyle\frac{1}{c(\ln c)^2}, & c>e.
 \end{cases}
\]
This function is strictly decreasing, takes values in $(0,1]$, and
is integrable on $(1,\infty)$. For $M> e$,
\begin{equation}\label{eq:log-counter-tail}
        \int_M^\infty\Lambda(c)\,dc=\frac1{\ln M}.
\end{equation}

The Puiseux expansion of a bounded semialgebraic function near zero implies that $v_0$ exists and that, for some $\alpha\in(0,1)$, the function
$\lambda\mapsto v_\lambda$ is continuously differentiable for sufficiently small positive $\lambda$, with
\[
        \left|\frac{d}{d\lambda}v_\lambda\right|
        =o(\lambda^{\alpha-1}).
\]
For $c>e$, the derivative $\Lambda'$ of $\Lambda$ at $c$ is
\[
 \Lambda'(c)
 =
 -\frac{\Lambda(c)}c
 \left(1+\frac2{\ln c}\right).
\]
Therefore,
\[
 \left|\frac{d}{dc}v_{\Lambda(c)}\right|
 =o\!\left(c^{-1-\alpha}(\ln c)^{-2\alpha}\right).
\]

Fix $A>0$. By the mean value theorem,
\[ \sup_{\substack{c'\ge M\\|c'-c|\le A}}
 \frac{|v_{\Lambda(c')}-v_{\Lambda(c)}|} {\Lambda(c)}
 =
 o\!\left(c^{-\alpha}(\ln c)^{2-2\alpha}\right)
 \longrightarrow0
 \qquad(c\to\infty).
\]
Hence, \eqref{eq:slow-value} holds for all sufficiently large $M$.
Increasing $M$ if necessary, the limits $\Lambda(c)\to0$ and
$v_{\Lambda(c)}\to v_0$, together with
\eqref{eq:log-counter-tail}, give the remaining assertions.
\end{proof}

\begin{remark}[A finite family]\label{rem:counter-finite-family}
The function $\Lambda$ in Lemma~\ref{lem:counter} is independent of
$v$, $A$, and $\eta$. For any fixed finite family of bounded
semialgebraic functions, the estimates hold simultaneously with a
common $M$, obtained by taking the maximum of the finitely many
thresholds. Applying the lemma also to the function
$\lambda\mapsto\lambda$ gives, for any prescribed $\delta>0$,
\[
 |\Lambda(c')-\Lambda(c)|\le\delta\Lambda(c)
 \qquad(c,c'\ge M,\ |c'-c|\le A).
\]

For a fixed finite family one can also use $\Lambda(c)=c^{-1-\beta}$.
Indeed, take $\alpha\in(0,1]$ such that
$|v'_\lambda|=O(\lambda^{\alpha-1})$ for every member of the family.
For bounded $|c'-c|$ the left-hand side in \eqref{eq:slow-value}, after
division by $\Lambda(c)$, is $O(c^{\beta-(1+\beta)\alpha})$.
For $0<\alpha<1$, this exponent is negative exactly when
$0<\beta<\alpha/(1-\alpha)$. For $\alpha=1$, every $\beta>0$ works.
The strict
upper bound for $\alpha<1$ is sharp in general. For rational
$\alpha\in(0,1)$ and $v_\lambda=\lambda^\alpha$, a unit increment
gives a ratio asymptotic to
$(1+\beta)\alpha\,c^{\beta-(1+\beta)\alpha}$.
\end{remark}

The logarithmic choice also has variants that work for every bounded
semialgebraic $v$. For example, for large $c$ one may take
\[
 \Lambda(c)=
 \frac{1}{c\bigl(\prod_{j=1}^{k-1}\ln_j c\bigr)(\ln_k c)^2},
 \qquad
 \int_M^\infty\Lambda(c)\,dc=\frac1{\ln_k M},
\]
where $\ln_j$ is the $j$-fold iterated logarithm. More generally,
$\Lambda(c)=1/(cf(c))$ works if $f$ is eventually positive,
nondecreasing, and continuously differentiable, $\ln f(c)=o(\ln c)$,
$cf'(c)/f(c)=O(1)$, and $\int^\infty dc/(cf(c))<\infty$.
Indeed, $|\Lambda'(c)|=O(\Lambda(c)/c)$, so the ratio for bounded
increments is $O(c^{-\alpha}f(c)^{1-\alpha})=o(1)$.

\begin{lemma}[Mertens--Neyman estimate]\label{lem:MN-process}
Let $(\mathcal H_t)_{t\ge1}$ be a filtration. Let $s_t$, with values
in a finite set $S$, be $\mathcal H_t$-measurable, and let the uniformly
bounded $r_t$ be $\mathcal H_{t+1}$-measurable. For each $s\in S$
let $v_\lambda(s)$ be bounded and semialgebraic in $\lambda\in(0,1]$,
with limit $v_0(s)$ at zero. Fix $0<\eta<1$ and let $\Lambda$ be
as in Lemma~\ref{lem:counter}.

There exist $M>1$ and an integer $N_\eta$ with the following
property. Set $c_1=M$, $\lambda_t=\Lambda(c_t)$, and
\begin{equation}\label{eq:process-counter-update}
 c_{t+1}=\max\{M,\ c_t+r_t-v_{\lambda_t}(s_{t+1})+4\eta\}.
\end{equation}
If a probability measure satisfies
\begin{equation}\label{eq:process-one-step}
 \E[\lambda_t r_t+(1-\lambda_t)v_{\lambda_t}(s_{t+1})
      \mid\mathcal H_t]\ge v_{\lambda_t}(s_t)-\eta\lambda_t
 \qquad(t\ge1),
\end{equation}
then, for every stopping time $T$, almost surely on $\{T<\infty\}$,
\begin{align}
 \E[\underline r\mid\mathcal H_T]&\ge v_0(s_T)-5\eta,
 \label{eq:process-conditional-liminf}\\
 \E[\overline r_n\mid\mathcal H_T]&\ge v_0(s_T)-5\eta
 \qquad (n\ge N_\eta T).
 \label{eq:process-finite-lower}
\end{align}
The first bound holds for every initial counter $c_1\ge M$.
Applying the lemma to $-r_t$ and $-v_\lambda$ gives the corresponding
upper bounds for the expected upper limit and the expected average.
\end{lemma}

\begin{proof}
Fix $B\ge1$ bounding $|r_t|$ and $|v_\lambda(s)|$, and put $A=2B+4$.
By Lemma~\ref{lem:counter} and Remark~\ref{rem:counter-finite-family},
choose $M$ so that $\Lambda(M)<\eta$ and, for $c\ge M$,
\[
 \Phi(c):=\int_c^\infty\Lambda(x)\,dx\le\eta/4,
 \qquad \|v_{\Lambda(c)}-v_0\|_\infty\le\eta/4.
\]
If $c,c'\ge M$ and $|c'-c|\le A$, also require
\[
 \|v_{\Lambda(c')}-v_{\Lambda(c)}\|_\infty\le\eta\Lambda(c),
 \qquad |\Lambda(c')-\Lambda(c)|\le(\eta/A)\Lambda(c).
\]
Integrating the second inequality over the interval between $c$ and
$c'$ gives
\begin{equation}\label{eq:process-potential-increment}
 |\Phi(c')-\Phi(c)+\Lambda(c)(c'-c)|\le\eta\Lambda(c).
\end{equation}

Put $Y_t=v_{\lambda_t}(s_t)-\Phi(c_t)$. The counter update
\eqref{eq:process-counter-update} gives $|c_{t+1}-c_t|\le A$.
The first line below is a rearrangement of \eqref{eq:process-one-step}.
The next three follow, respectively, from the bound on the change of
$v_{\Lambda(c)}$ at state $s_{t+1}$, the potential estimate
\eqref{eq:process-potential-increment}, and the counter update.
\begin{align*}
 \E\!\left[v_{\lambda_t}(s_{t+1})-v_{\lambda_t}(s_t)
       +\lambda_t\bigl(r_t-v_{\lambda_t}(s_{t+1})\bigr)
       \,\middle|\,\mathcal H_t\right]
       &\ge -\eta\lambda_t,\\
 v_{\lambda_{t+1}}(s_{t+1})-v_{\lambda_t}(s_{t+1})
       &\ge -\eta\lambda_t,\\
 \Phi(c_t)-\Phi(c_{t+1})-\lambda_t(c_{t+1}-c_t)
       &\ge -\eta\lambda_t,\\
 \lambda_t(c_{t+1}-c_t)-\lambda_t\bigl(r_t-v_{\lambda_t}(s_{t+1})\bigr)
       &\ge 4\eta\lambda_t .
\end{align*}
Taking conditional expectations given $\mathcal H_t$ in the last three
lines and adding the four inequalities gives
\begin{equation}\label{eq:process-positive-drift}
 \E[Y_{t+1}-Y_t\mid\mathcal H_t]\ge\eta\lambda_t .
\end{equation}
Hence $(Y_t)$ is a bounded submartingale and converges almost surely
and in $L^1$ to $Y_\infty$. Summing
\eqref{eq:process-positive-drift} conditionally at any fixed
stage $k$ gives
\[
 \E\left[\sum_{t=k}^\infty\lambda_t\,\middle|\,\mathcal H_k\right]
 \le K_\eta,\qquad K_\eta=(2B+\eta)/\eta .
\]
In particular, $\lambda_t\to0$ and $c_t\to\infty$ almost surely.
Since $\Phi(c_t)\to0$, we have $v_{\lambda_t}(s_t)\to Y_\infty$.
The bound
$|v_{\lambda_t}(s_{t+1})-v_{\lambda_{t+1}}(s_{t+1})|\le\eta\lambda_t$
then gives $v_{\lambda_t}(s_{t+1})\to Y_\infty$.
Eventually the barrier $M$ is inactive, so
$r_t=v_{\lambda_t}(s_{t+1})-4\eta+c_{t+1}-c_t$.
In the Ces\`aro average the counter increments telescope, and $c_t\ge M$
gives $\underline r\ge Y_\infty-4\eta$. Since
$\E[Y_\infty\mid\mathcal H_k]\ge Y_k\ge v_0(s_k)-\eta/2$,
this proves \eqref{eq:process-conditional-liminf} at $k$ for
any $c_1\ge M$.

For the finite-horizon estimate, the truncation at $M$ in
\eqref{eq:process-counter-update} raises the untruncated value by at most
$A\mathbf1_{\{c_{t+1}=M\}}$. On this event $\lambda_{t+1}=\Lambda(M)$.
Since $v_{\lambda_t}(s_{t+1})\ge Y_{t+1}-\eta\lambda_t$, we obtain
\[
 r_t\ge Y_{t+1}-4\eta+c_{t+1}-c_t
              -\eta\lambda_t-\frac{A}{\Lambda(M)}\lambda_{t+1}.
\]
Sum from $k$ to $n$. The counter increments telescope to
$c_{n+1}-c_k\ge M-c_k$. For $t\ge k$,
$\E[Y_{t+1}\mid\mathcal H_k]\ge Y_k$, and the conditional expected
sum of the last two error terms is bounded in absolute value by
$(\eta+A/\Lambda(M))K_\eta$. Bounding the first $k-1$ payoffs
below by $-B$ and using $Y_k\le B$ gives
\begin{equation}\label{eq:finite-accounting}
 \E[\overline r_n\mid\mathcal H_k]\ge
 Y_k-4\eta-
 \frac{c_k-M+2B(k-1)+(\eta+A/\Lambda(M))K_\eta}{n}
 \qquad(n\ge k).
\end{equation}
For $c_1=M$, we have $c_k-M\le A(k-1)$. Choose $N_\eta$ so
that $(A+2B+(\eta+A/\Lambda(M))K_\eta)/N_\eta\le\eta/2$.
For $n\ge N_\eta k$ the fraction in \eqref{eq:finite-accounting}
is then at most $\eta/2$. Since $Y_k\ge v_0(s_k)-\eta/2$,
this gives \eqref{eq:process-finite-lower} at stage $k$.
Restricting the two bounds to $\{T=k\}$ for each $k$ proves
them at every finite stop.
\end{proof}

\subsection{The mutually agreed play}

Fix $0<\eta<1/2$ and take $M$ large enough for the estimates of
Lemma~\ref{lem:MN-process} to hold for all the functions
$\underline v^i_\lambda$, $i\in I$, and their negatives. Since
$I$ is finite, take the same $N_\eta$ for all of them. As long as no
player has deviated, prescribe a pure strategy profile $\alpha^\eta$
as follows. Initially $c_1^i=M$. At stage $t$, put
$\lambda_t^i=\Lambda(c_t^i)$ and prescribe a pure
$\eta\boldsymbol\lambda_t$-equilibrium $a_t$ of
$G_{\boldsymbol\lambda_t}(s_t)$. After $s_{t+1}$ is observed,
update each counter by
\begin{equation}\label{eq:vector-counter-update}
 c_{t+1}^i=\max\{M,\ c_t^i+r_t^i-
                   \underline v^i_{\lambda_t^i}(s_{t+1})+4\eta\}.
\end{equation}
These choices can be fixed recursively on the tree of state
histories consistent with $\alpha^\eta$. This tree has finitely
many nodes at each stage.

By \eqref{eq:aux-above-minmax}, the one-step condition
\eqref{eq:process-one-step} holds for each player. Thus, for every
prescribed history $h_k$ of positive probability, the two conditional
expectations
\begin{equation}\label{eq:cooperative-estimates}
 \E^s_{\alpha^\eta}[\underline{r^i}\mid h_k],
 \qquad
 \E^s_{\alpha^\eta}[\overline{r^i}_n\mid h_k]
 \quad (n\ge N_\eta k)
\end{equation}
are at least $\underline v^i(s_k)-5\eta$. The finite average in
this display starts at stage~1.

\subsection{Punishment and the first deviation}

To punish player~$i$, start a fresh counter at $M$. At state $s$
and current discount $\lambda$, the other players choose a pure
profile $b^{-i}$ for which the supremum in
\eqref{eq:shapley-minmax} is at most
$\underline v^i_\lambda(s)+\eta\lambda$. Update the counter by
\eqref{eq:process-counter-update} applied to $-r^i$ and
$-\underline v^i_\lambda$. The one-step condition for these data
holds against every action, and hence against every behavioral
strategy, of player~$i$. A measurable choice of $b^{-i}$ can be made
by enumerating a countable dense subset of $A^{-i}(s)$ and using the
first profile within $\eta\lambda$ of the infimum. Indeed,
$\lambda\mapsto\underline v^i_\lambda(s')$ is continuous for
$\lambda>0$ by the discounted contraction argument in
Section~\ref{subsec:discounted-individual-rationality}. By continuity
in $a^i$, the supremum for each candidate $b^{-i}$ is a countable
supremum of continuous functions of $\lambda$, hence Borel. Write $\pi^{-i}_\eta$ for this punishment. By the
upper-bound form of Lemma~\ref{lem:MN-process}, for every initial
state $s'$ and every $\tau^i$,
\begin{equation}\label{eq:punishment-limsup}
 \E^{s'}_{(\pi^{-i}_\eta,\tau^i)}\overline{r^i}
 \le \underline v^i(s')+5\eta .
\end{equation}
The finite-horizon bound of the same lemma gives
$\E^{s'}_{(\pi^{-i}_\eta,\tau^i)}[\overline{r^i}_\ell]
\le \underline v^i(s')+5\eta$ for every $\ell\ge N_\eta$,
counting stages from the start of punishment.

Complete $\alpha^\eta$ to a strategy profile $\sigma^\eta$ by
switching to $\pi^{-i}_\eta$ from the stage following player~$i$'s
first observed deviation. Fix an arbitrary order on the players
to break ties if several first deviate together, and prescribe any
strategy for the player being punished.

Fix a history $h_t$ on the prescribed play. Write $a$ for the
prescribed profile, $b^i$ for an alternative action, and
$\lambda=\lambda_t^i$. For a function $w$ on $S$ abbreviate
$\sum_{s'}q(s_t,a)[s']w(s')$ to $q(s_t,a)w$.
The auxiliary equilibrium inequality gives
\[
 (1-\lambda)\bigl(q(s_t,a^{-i},b^i)-q(s_t,a)\bigr)
                \underline v^i_\lambda
 \le \lambda\bigl(r^i(s_t,a)-r^i(s_t,a^{-i},b^i)+\eta\bigr).
\]
The difference of stage payoffs is at most $2R$, and replacing
$\underline v^i_\lambda$ by $\underline v^i$ changes each continuation
expectation by at most $\eta$. Since $\lambda/(1-\lambda)\le 2\eta$
for $\lambda\le\eta<1/2$, the increase in the expected continuation
minmax payoff is at most $2\eta(2R+\eta)+2\eta\le(4R+4)\eta$. Hence
\begin{equation}\label{eq:first-deviation-value}
 q(s_t,a^{-i},b^i)\underline v^i
 \le q(s_t,a)\underline v^i+D\eta,
 \qquad D=4R+4 .
\end{equation}

Fix $s$, $i$, and a behavioral deviation $\tau^i$. At a prescribed
history $h_t$ draw $b^i$ according to $\tau^i(h_t)$. In each play
let $T$ be the first stage at which $b^i\ne a^i$. In the deviating
play $b^i$ is player~$i$'s actual action. In the prescribed play it
is an auxiliary draw and the players take the prescribed action $a$.
In either play, conditional on reaching $h_t$ without a prior
departure, the probability of $T=t$ is
$1-\tau^i(h_t)(\{a^i\})$. Conditional on $T>t$, the next state
has law $q(s_t,a)$ in both plays. Induction
in $t$ gives the same law of $(T,h_T)$ on finite stops. The restrictions
to $\{T=\infty\}$ agree as well, by taking limits on events determined
by finite histories.

On $\{T<\infty\}$ the punishment counter restarts at $M$ at stage
$T+1$. At this stopping time, apply the upper bound in
Lemma~\ref{lem:MN-process} conditional on $\mathcal H_{T+1}$ to the
restarted process with initial state $s_{T+1}$.
The one-step inequality holds for every continuation strategy of
player~$i$, and the finite prefix does not affect $\overline{r^i}$.
Thus \eqref{eq:punishment-limsup} bounds her conditional expected
upper average by $\underline v^i(s_{T+1})+5\eta$. Taking conditional
expectations at $(T,h_T)=(t,h_t)$ and applying
\eqref{eq:first-deviation-value} to each proposed action $b^i\ne a^i$
gives
\begin{equation}\label{eq:dev-stop}
 \E^s_{((\sigma^\eta)^{-i},\tau^i)}
      [\overline{r^i}\mid T=t,h_t]
 \le q(s_t,a)\underline v^i+(D+5)\eta .
\end{equation}
For the finite-horizon comparison, suppose $n-t\ge N_\eta$.
Conditional on the history at $t+1$, the restarted punishment bounds
the expected average over stages $t+1,\ldots,n$ by
$\underline v^i(s_{t+1})+5\eta$. The first $t$ payoffs are at most
$R$, and $\underline v^i(s_{t+1})\ge -R$. Hence including the first
$t$ stages raises this upper bound by at most $2Rt/n$. Conditioning
on $(T,h_T)=(t,h_t)$ and using \eqref{eq:first-deviation-value} gives
\[
 \E^s_{((\sigma^\eta)^{-i},\tau^i)}
       [\overline{r^i}_n\mid T=t,h_t]
 \le q(s_t,a)\underline v^i+(D+5)\eta+2Rt/n .
\]

In the prescribed play the auxiliary draw is independent of the
next state and future play conditional on $h_t$. Apply
\eqref{eq:cooperative-estimates} at the prescribed history $h_{t+1}$
and average over $s_{t+1}$. Both
\[
 \E^s_{\sigma^\eta}[\underline{r^i}\mid T=t,h_t],
 \qquad
 \E^s_{\sigma^\eta}[\overline{r^i}_k\mid T=t,h_t]
 \quad(k\ge N_\eta(t+1))
\]
are at least $q(s_t,a)\underline v^i-5\eta$.
Given $\varepsilon>0$, choose $0<\eta<1/2$ with
$(D+11)\eta\le\varepsilon$ and choose an integer
$m_\varepsilon\ge\max\{2N_\eta,2R/\eta\}$. For every
$n>m_\varepsilon t$, we have $n-t\ge N_\eta$ and $2Rt/n\le\eta$,
so the deviator's expected $n$-stage average is at most
$q(s_t,a)\underline v^i+(D+6)\eta$. For every $k>m_\varepsilon t$,
we have $k\ge N_\eta(t+1)$, so the prescribed expected $k$-stage
average is at least $q(s_t,a)\underline v^i-5\eta$. Subtracting
gives \eqref{eq:stop-both-finite} for all such $n$ and $k$.
Together with \eqref{eq:dev-stop}, the same lower bounds give
\eqref{eq:stop-limit} and \eqref{eq:stop-finite}. Couple the two plays
with their stopping times as in
Section~\ref{subsec:marked-histories}. On $\{T=\infty\}$ their
payoff streams agree. If $\{T<\infty\}$ has positive probability,
averaging \eqref{eq:stop-limit} conditional on this event gives
\eqref{eq:coupling-partition}. Hence $\sigma^\eta$ is the
lim-average $\varepsilon$-equilibrium asserted in
Theorem~\ref{thm:main}. \qed

\begin{remark}\label{rem:dense-actions}
The same proof applies when each bounded action set is dense in its
semialgebraic closed convex hull and the stage payoffs and transition
probabilities extend to multi-affine functions on the product of these
hulls. Indeed, taking the infimum
and supremum in \eqref{eq:shapley-minmax} over the dense sets gives
the same operator as taking them over their closures. This follows
from uniform continuity of the multi-affine extensions on the compact
product. Barycenters of independent mixed actions belong to those
closures and can be approximated by admissible actions. Thus the
discounted minmax functions are the same as for the closed action
sets. The auxiliary equilibria and punishment actions are approximated
inside the original sets to the required accuracy $\eta\lambda^i$.
\end{remark}

\begin{remark}[Uniform $\varepsilon$-equilibrium]\label{rem:uniform-equilibrium}
The proof of Theorem~\ref{thm:main} permits a player to accumulate
high payoffs and then face a predictable period of payoffs below her
minmax level. If this period occupies a fixed fraction of the horizon,
she can gain by following her strategy up to its onset and then
securing her minmax payoff. The following example gives such a gain
at arbitrarily large horizons.

The game has two players and two states. Play starts in $s$. The other
state, $s^*$, is absorbing. There each player has a single action, the stage
payoff vector is $(1,0)$, and the next state is $s^*$ with probability
one. Player~2's payoff is zero in both states.

At $s$, player~1's pure actions are $S$ and $C$, and player~2's are
$H$, $L$, and $B$. Each entry in the table gives player~1's payoff
at the current stage and the state at the next stage.
\[
\begin{array}{c|ccc}
  & H & L & B \\ \hline
 S & (0,s) & (0,s) & (0,s) \\
 C & (1,s) & (-1,s) & (-1,s^*)
\end{array}
\]
The players choose observable mixed actions
$x\in\Delta(\{S,C\})$ and $y\in\Delta(\{H,L,B\})$.
At $s$ the stage payoff to player~1 is $x_C(y_H-y_L-y_B)$, and
the next state is $s^*$ with probability $x_Cy_B$ and $s$ otherwise.
Player~1 can secure zero by always playing $S$, and player~2 can
hold her payoff to at most zero by always playing $L$. Hence
$\underline v^1_\lambda(s)=0$ for every $\lambda$.

While play remains in $s$, prescribe $C$ to player~1. In each block
$k=0,1,\ldots$, prescribe $H$ to player~2 for $3\cdot2^k$ stages.
For the next $2^k$ stages, prescribe a mixture of $B$ and $L$ with
probability $p_t=\lambda_t^1/(1-\lambda_t^1)$ on $B$. Since
$0<\lambda_t^1=\Lambda(c_t^1)\le\Lambda(M)<1/2$, we have $0<p_t<1$.
Both prescriptions are exact equilibria of the auxiliary game.
Player~2's auxiliary payoff is also identically zero, so every action
is a best reply for her. Against $H$, player~1 prefers $C$. Against
the mixture, $C$ and $S$ both give auxiliary payoff zero, since
$-\lambda_t^1+(1-\lambda_t^1)p_t=0$.
Before absorption at least three quarters of every prefix are spent
playing $H$. Hence \eqref{eq:vector-counter-update} gives
$c_t^1\ge M+(t-1)/2$ while in $s$. Since $p_t\le 2\lambda_t^1$ and $\Lambda$ is decreasing
and integrable, we can take $M$ large enough that the probability of ever
absorbing under the prescribed profile is at most
$2\sum_{t\ge1}\Lambda(M+(t-1)/2)<1/4$.

Let $D$ be the event that play never leaves $s$. On $D$, player~1's
cumulative average in block $k$ is highest at the end of the $H$ phase
and lowest at the end of the block. The former average is $(5\cdot2^k-2)/(7\cdot2^k-4)$, which tends to $5/7$.
The latter is exactly $1/2$ in every block. On $D^c$ the average
converges to the absorbing payoff~$1$. Hence, under the prescribed
profile $\sigma$,
\[
 \E^s_\sigma[\overline{r^1}-\underline{r^1}]
 =\mathbb P^s_\sigma(D)\left(\frac57-\frac12\right)
 >\frac{9}{56}.
\]
Thus \eqref{eq:Erobustpatientequilibrium} fails for
$\varepsilon\le 9/56$ even when $\tau^1=\sigma^1$.

Let $n_k$ be the last stage of block $k$. Player~1 can switch to $S$
for the last $2^k$ stages of this block, retaining all her earlier
payoffs. If the prescribed play stays in $s$ through $n_k$, this
deviation gains $2^k$ in total. On the remaining plays it loses at
most $2^k$. Since $n_k=4(2^{k+1}-1)<8\cdot2^k$, the expected gain in
the $n_k$-stage average exceeds $1/16$ for every $k$. The deviation
depends on $k$, whereas a uniform equilibrium requires a common
horizon threshold for all deviations. Thus, for
$0<\varepsilon<1/16$, the construction can yield a lim-average
$\varepsilon$-equilibrium that fails the uniform $\varepsilon$-equilibrium
condition. In this same game the stationary profile $(S,L)$ is an exact
equilibrium at every finite horizon.
\end{remark}

\section{Consequences}
\label{sec:consequences}

\subsection{Finite stochastic games with observable mixed actions}

The main theorem applies immediately to finite stochastic games in which
the mixed action chosen by each player is observable.

Consider a finite stochastic game with finite pure-action sets
$B^i(s)$.  Replace the action set of player $i$ at state $s$ by
\[
        A^i(s)=\Delta(B^i(s)),
\]
the simplex of mixed actions over $B^i(s)$.  If
$x=(x^i)_{i\in I}\in A(s)$ is a profile of mixed actions, define the
stage payoff and transition probabilities by their multi-affine
extensions from pure actions.
\[
 r^i(s,x)
 =
 \sum_{a\in\prod_j B^j(s)}
 \left(\prod_{j\in I}x^j(a^j)\right)r^i(s,a),
\]
and
\[
 q(s,x)[s']
 =
 \sum_{a\in\prod_j B^j(s)}
 \left(\prod_{j\in I}x^j(a^j)\right)q(s,a)[s'].
\]

Each $A^i(s)$ is a compact convex semialgebraic subset of a
finite-dimensional Euclidean space, and the extended payoff and
transition functions are multi-affine. Hence Theorem~\ref{thm:main}
yields the following consequence.

\begin{corollary}
\label{cor:observable-mixed}
Every finite stochastic game in which the mixed action chosen by each
player is observable has, for every $\varepsilon>0$, a lim-average
$\varepsilon$-equilibrium. The profile can be chosen with all three
additional properties of Theorem~\ref{thm:main}.
\end{corollary}

The observability assumption is important.  In the usual model of a
finite stochastic game, a player's mixed action is private and only the
realized pure action is observed.  In the model of
Corollary~\ref{cor:observable-mixed}, the mixed action itself is the
observable action chosen by the player. Section~\ref{sec:introduction}
gives a population interpretation in which the observed mixed action
records the fractions of a type choosing each pure action.

\subsection{Equilibrium payoffs for a fixed patient valuation}

Fix $u\in\mathcal U$. For a strategy profile $\sigma$ and initial
state $s$, let
\[
 \gamma^i_u(\sigma)(s)=u(\E^s_\sigma r^i).
\]
This is well defined since $\E^s_\sigma r^i$ is a bounded
deterministic stream. As $u$ varies, its values fill the interval
from $\underline{\E^s_\sigma r^i}$ to $\overline{\E^s_\sigma r^i}$.
Indeed, its endpoints are attained, and $\mathcal U$ is convex.

\begin{definition}
\label{def:u-equilibrium-payoff}
Fix a patient valuation $u$.  A vector
$x=(x^i)_{i\in I}\in\mathbb R^I$ is a
\emph{$u$-equilibrium payoff} from the initial state $s$ if, for every
$\varepsilon>0$, there exists a strategy profile $\sigma$ such that
\[
        |\gamma^i_u(\sigma)(s)-x^i|\leq\varepsilon
        \qquad\text{for every }i,
\]
and
\[
 \gamma^i_u(\sigma^{-i},\tau^i)(s)
 -
 \gamma^i_u(\sigma)(s)
 \leq\varepsilon
\]
for every player $i$ and every unilateral deviation
$\tau^i$.
\end{definition}

\begin{corollary}
\label{cor:u-equilibrium-payoff}
Under the assumptions of Theorem~\ref{thm:main}, for every patient
valuation $u$ and every initial state $s$, there exists a
$u$-equilibrium payoff.
\end{corollary}

\begin{proof}
Let $\varepsilon_j\downarrow0$ and choose a lim-average
$\varepsilon_j$-equilibrium $\sigma_j$ for each $j$. By
Proposition~\ref{prop:implications}, for every $i$ and $\tau^i$,
\[
 \gamma^i_u(\sigma_j^{-i},\tau^i)(s)
 \le\gamma^i_u(\sigma_j)(s)+\varepsilon_j .
\]
The vectors $(\gamma^i_u(\sigma_j)(s))_{i\in I}$ are bounded.
Pass to a subsequence converging to $x$. Given $\varepsilon>0$,
choose $j$ on this subsequence so that $\varepsilon_j\le\varepsilon$
and $|\gamma^i_u(\sigma_j)(s)-x^i|\le\varepsilon$ for all $i$.
Then $\sigma_j$ satisfies both requirements of
Definition~\ref{def:u-equilibrium-payoff}.
\end{proof}

The subsequence, and hence the payoff vector obtained in the proof,
may depend on $u$.

\section*{Acknowledgments}

This research was partially supported by the Israel Science Foundation\linebreak (grant No.~992/23).

The results of the present paper were obtained before the use of ChatGPT in its preparation and were presented at the Alpine Game Theory Symposium in Grenoble on June 26, 2023.

In preparing and revising the manuscript, the author used ChatGPT to discuss mathematical questions, examine proofs, and refine the exposition. He asked Claude to review a near-final draft and adopted some of its editorial suggestions. The author takes full responsibility for the final manuscript and its mathematical content.

\end{document}